\documentclass[a4paper,11pt]{article}
\ifdefined\pdftexversion\pdfoutput=1\fi
\usepackage{jheppub}
\usepackage[T1]{fontenc}
\usepackage{amsmath,mathtools,booktabs,array,placeins,needspace}
\usepackage{xcolor}
\newif\ifshowrevisions
\showrevisionstrue

\graphicspath{{figures/}}
\newcommand{\ii}{\mathrm{i}}
\newcommand{\dd}{\mathrm{d}}
\newcommand{\RePart}{\operatorname{Re}}
\newcommand{\ImPart}{\operatorname{Im}}
\newcommand{\asw}{\mathfrak a}
\newcommand{\baseRTS}{r_b=1,\ r_s=4/5,\ h=1,\ q=2}

\hypersetup{pdftitle={Scalar perturbations of rotating topological stars},
 colorlinks=true,citecolor=blue,linkcolor=blue,urlcolor=blue}
\title{Scalar perturbations of rotating topological stars}
\author[1,4]{Zoujian Cao,}
\author[1]{Giorgio Di Russo,}
\author[1,2,3]{and Chenghao Yuan}
\affiliation[1]{School of Fundamental Physics and Mathematical Sciences, Hangzhou Institute for Advanced Study, University of Chinese Academy of Sciences (HIAS-UCAS), 310024 Hangzhou, China}
\affiliation[2]{Institute of Theoretical Physics, Chinese Academy of Sciences, Beijing 100190, China}
\affiliation[3]{University of Chinese Academy of Sciences, Beijing 100049, China}
\affiliation[4]{School of Physics and Astronomy, Beijing Normal University, Beijing 100875, China}
\emailAdd{zjcao@bnu.edu.cn} 
\emailAdd{gdr65248@gmail.com} 
\emailAdd{yuanchenghao24@mails.ucas.ac.cn} 
\abstract{We study neutral massless scalar waves on rotating
topological stars (RTS) and rotating black strings (RBS) at vanishing asymptotic
Kaluza--Klein (KK) momentum. For the RTS, vanishing KK momentum fixes the
Fourier momentum along the original circle to \(p=\xi^t\omega\), where
\(\xi^t\) is the time shift of the compact identification, while the
azimuthal twist selects the allowed azimuthal numbers and fixes the
regular behaviour at the cap. We compute the spectrum with coupled
angular and radial Leaver continued fractions and direct integration.
Radiation can be trapped between the cap and an exterior barrier,
giving extremely long-lived modes. We express the quasinormal mode
condition as the quantization of the dual period of the quantum
Seiberg--Witten curve. The same curve determines the dynamical tidal
response, whose poles lie close to the real parts of the trapped-mode
frequencies. The static scalar Love number vanishes. For the black string we
follow the co-rotating modes near the superradiant threshold as the
horizons coalesce, compare the JWKB approximation near the maximum of the potential with Leaver's method,
derive the spin corrections to the orbital frequency and Lyapunov
exponent of the equatorial null orbit, and compute the superradiant
amplification of incident waves. In contrast, the regular cap of the
star reflects the full incident flux.}

\begin{document}
\maketitle

\section{Introduction}

In general relativity (GR), linear perturbations probe the geometry of a
compact object and the wave conditions at its inner boundary. After a
binary merger, the gravitational wave (GW) signal is dominated in the
ringdown by quasinormal modes (QNMs), the damped oscillations of the
remnant \cite{Kokkotas:1999bd,Berti:2009kk}. Shortly after the merger the
remnant is still dynamical: its mass and angular momentum evolve as it
absorbs radiation and matter, and the ringdown frequencies acquire a
time dependence \cite{Redondo-Yuste:2023ipg,Capuano:2024qhv}. Once
the background has settled, linear perturbations of the stationary
remnant provide an accurate description, and the QNM spectrum sets the
oscillation and damping scales of the free response. Tidal
coefficients describe instead the response to an applied field, and
can be computed with the same perturbative machinery. Both depend on the inner boundary condition.
At a future horizon it is purely ingoing. At a smooth cap it is set by
regularity, and waves trapped behind an exterior barrier can give rise
to narrow resonances, whose long lifetimes distinguish horizonless
objects from black holes (BHs).

For a broad class of geometries, including Kerr BHs and many
solutions of supergravity, linear perturbations separate into ordinary
differential equations (ODEs) of Heun type, most often confluent Heun
equations (CHEs) with two regular singularities and one irregular singularity at infinity \cite{Bianchi:2022wku}. Their solutions are not known in
closed form, and the spectral problem reduces to connecting the local
solutions at the inner boundary to those at infinity. A classic
approach is the Mano--Suzuki--Takasugi (MST) method, which expands the
solutions in series of hypergeometric and Coulomb wave functions
controlled by a renormalized angular momentum \cite{Mano:1996vt,Mano:1996mf,
Sasaki:2003xr}. It has been widely used to compute post-Newtonian
solutions and self-force fluxes. More recently, the same equations have
been identified with the quantum Seiberg--Witten (qSW) curves of
\(\mathcal N=2\) supersymmetric \(SU(2)\) gauge theories in the
Nekrasov--Shatashvili (NS) limit \cite{Nekrasov:2009rc,Aminov:2020yma,
Bianchi:2021mft}. In this correspondence the quantum periods provide
the characteristic exponents, and the connection formulae follow from
the gauge-theory partition functions or from irregular Liouville
conformal blocks \cite{Bonelli:2022ten,Consoli:2022eey}.
The Seiberg--Witten framework has recently been applied to the mode
stability of massless scalar perturbations of RTSs \cite{Giorgi:2026cnk}.
Quantization conditions for QNMs
and tidal responses can then be written in closed form as series in
the instanton counting parameter. In our conventions the radial qSW
period is related to the MST renormalized angular momentum
\(\nu_{\rm MST}\) by \(\asw=\nu_{\rm MST}+\tfrac12\) on the branch
continuous from \(\asw=\ell+\tfrac12\) at zero frequency
\cite{Bianchi:2026lwm}. In the eikonal limit this period is related
to the radial action of the corresponding geodesic
\cite{Bini:2025ltr,Bini:2025bll,Bini:2026uqw,Cipriani:2025ikx}.

Topological stars (TSs) realize such caps in five-dimensional
Einstein--Maxwell theory with a compact fifth dimension, which shrinks
smoothly at the cap and is supported by electric and magnetic
fluxes \cite{Bah:2020ogh,Bah:2020pdz}. For static TSs with two photon
spheres, scalar modes can be trapped near the stable inner orbit or
associated with the barrier at the unstable outer orbit
\cite{Heidmann2023Cavity,Bianchi2023TopStars}. Their finite-frequency
tidal response has also been computed \cite{DiRusso2024Tidal}.

To assess the stability of these solutions, charged perturbations have
also been studied \cite{Cipriani:2024ygw}. The natural charged probes
are strings, which couple electrically to the two-form potential whose
field strength is the three-form electric flux. In the black string
regime, the same setting exhibits charge superradiance
\cite{Brito:2015oca}. Studies of coupled gravitational and electromagnetic
perturbations of static magnetized black strings and TSs found that
odd-parity perturbations decay \cite{Bena:2024hoh,Dima:2024cok}.
For certain ranges of the magnetic flux, spherically symmetric
even-parity perturbations can trigger a Gregory--Laflamme instability
of black strings or a Gross--Perry--Yaffe instability of TSs
\cite{Gregory:1993vy,Bena:2024hoh}. The nonlinear evolution of
nonrotating TSs under radial perturbations, including the fate of
unstable configurations, has been studied in ref.~\cite{Dima:2026ram}.

\begingroup
\emergencystretch=2em
Although TSs carry charge, outside their photon spheres they closely
mimic a Schwarzschild black hole, which makes them natural horizonless
alternatives in gravitational-wave modelling. Scalar wave fluxes on
TSs have been computed in the self-force approach
\cite{Bianchi:2024vmi}. The emission has been studied for circular
orbits \cite{Bianchi:2024rod,Melis:2024kfr} and for hyperbolic orbits
\cite{DiRusso:2025lip,Bianchi:2025aei}.

Two rotating generalizations of TSs have recently been constructed.
Ref.~\cite{Bianchi:2025uis} found a three-parameter family of smooth,
horizonless rotating solutions of five-dimensional Einstein--Maxwell
theory with a Chern--Simons term, with a stringy origin in three-charge
brane systems. The family interpolates between Kerr and the static TS,
and smoothness requires a quantized angular momentum. The shrinking
circle then combines a translation along the compact direction with
time and azimuthal shifts, so that the solution approaches a
\(\mathbb Z_q\) orbifold of \(\mathbb R^{1,3}\times S^1\) rather than
standard Kaluza--Klein (KK) asymptotics. Ref.~\cite{Heidmann:2025pbb}
instead built rotating TSs in five-dimensional minimal supergravity
from a Kerr--Taub--bolt geometry. These solutions are smooth with
standard KK asymptotics, carry angular momentum and electric
and magnetic charges, and form a discrete tower labeled by a quantum
number that controls the spin. They can approach, in conserved charges,
a highly boosted Kerr black string. In both families geodesics and
scalar perturbations separate. In this work we consider the family of
ref.~\cite{Bianchi:2025uis}, whose twisted identification determines
the allowed modes. For related rotating solutions obtained from running Kerr--Taub--bolt
geometries, see Bena and Lochet \cite{Bena:2025usu}.\par
\endgroup

The scalar dynamics of both rotating families has been compared in
ref.~\cite{Bianchi:2026lwm}, which studies multipole moments,
geodesics, quasinormal modes and tidal responses of rotating TSs and
rotating Kerr--Taub--bolt geometries in the KK-neutral sector. They find no sign of linear instability and real tidal
Love numbers at small frequency, as expected in the absence of a
horizon.

Our analysis complements this work in three respects. First, we consider
large multipoles, where a scalar wave can be trapped between the
regular cap and the exterior barrier, and we characterize these
extremely long-lived modes together with the resonances just above
the barrier. Second, we extend the tidal analysis to finite frequency:
we locate the poles of the dynamical response, compare them with the
real parts of the trapped modes, and show that the static scalar Love
number vanishes. Finally, we study the black-string branch of the same
solution, where a horizon replaces the cap. There we follow the
co-rotating modes near the superradiant threshold as the horizons
coalesce, derive the spin corrections to the eikonal frequencies and
Lyapunov exponent, and compute the superradiant amplification of
incident waves, in contrast with the full reflection at the cap of
the star.

The paper is organized as follows. In section~\ref{sec:geometry} we
review the rotating geometries and their compactifications. For the
RTS, the shrinking circle combines a translation along \(y\) with time
and azimuthal shifts. We consider neutral massless scalars with
vanishing KK momentum \(\hat p\) in the asymptotic rest frame, which
fixes the Fourier momentum along \(y\) to \(p=\xi^t\omega\), where
\(\xi^t\) is the time-shift coefficient of the identification. For
coprime twist integers \(h,q\), single-valuedness then requires the
cap index \(n_y=-mh/q\) to be an integer, so that \(q\mid m\), and
\(n_y\) fixes the regular behaviour \(R\sim(r-r_+)^{|n_y|/2}\) at the
cap.

In section~\ref{sec:qnm} we separate the wave equation, imposing
\(p=\xi^t\omega\) at each trial frequency, and analyse the radial
potential. At large multipole it develops an exterior barrier behind
which waves can be trapped. We compute the QNMs with coupled angular
and radial Leaver continued fractions (CFs) and check selected roots by
direct integration.

In section~\ref{sec:sw} we map the radial confluent Heun equation to
a qSW curve. Requiring the regular solution at the cap to be purely outgoing
at infinity gives a quantization condition on the quantum periods.
The same periods determine the dynamical scalar tidal Love number
(TLN) through the ratio of the response and source coefficients of
the regular solution. We compare its poles with the real parts of
the weakly damped QNMs.

Section~\ref{sec:rbs} treats the RBS, which obeys
the same local separated equation with an untwisted compactification,
so that \(\hat p=0\) requires \(p=0\). In section~\ref{sec:rbs-ne} we
follow the co-rotating modes near the superradiant threshold as the
horizons coalesce. We compare the frequencies obtained by matching the near and far solutions with those obtained from the qSW periods and Leaver's
continued fractions. In section~\ref{sec:rbs-prompt} we compare
the Jeffreys--Wentzel--Kramers--Brillouin (JWKB) approximation with
Leaver's method, following ref.~\cite{Cipriani:2024ygw}. In
section~\ref{sec:rbs-eikonal} we derive the slow-rotation corrections
to the frequency and Lyapunov exponent of the equatorial null orbit
that controls the co-rotating modes with \(m=\ell\gg1\). In
section~\ref{sec:rbs-amp} we compute the superradiant amplification of
a co-rotating incident wave, comparing low-frequency matching with
direct integration across the threshold.

We summarize our results in the conclusions.
Appendix~\ref{app:modes} collects the numerical spectra and
appendix~\ref{app:angular} specifies the angular eigenvalue
conventions.

\section{Rotating geometries and compactification}\label{sec:geometry}
\subsection{Five-dimensional geometry}

We follow the coordinates and rotation conventions of
ref.~\cite{Bianchi:2025uis}. Set \(\chi=\cos\theta\) and write the
metric as
\begin{equation}
 \dd s^2=G_{AB}\dd x^A\dd x^B+
 \Sigma\left(\frac{\dd r^2}{\Delta}+
                   \frac{\dd\chi^2}{1-\chi^2}\right),
 \qquad (x^A)=(t,y,\phi),
 \label{eq:metric}
\end{equation}
where
\begin{equation}
 \Sigma=r^2+a^2\chi^2,\qquad
 \Delta=(r-r_s)(r-r_b)+a^2,\qquad
 a^2=a_s^2-a_b^2,\qquad r_s a_b^2=r_b a_s^2.
 \label{eq:geometry}
\end{equation}
The components needed for the Killing directions are
\begin{align}
 g_{tt}&=-1+\frac{r_sr}{\Sigma}
                -\frac{r_sr_b a_s^2\chi^2}{\Sigma^2},\qquad
 g_{yy}=1-\frac{r_br}{\Sigma}
                -\frac{r_sr_b a_b^2\chi^2}{\Sigma^2},\notag\\
 g_{ty}&=\frac{r_sr_b a_sa_b\chi^2}{\Sigma^2},\notag\\
 g_{t\phi}&=-\frac{r_sa_s(1-\chi^2)}{\Sigma}
          \left(r-\frac{r_ba^2\chi^2}{\Sigma}\right),\notag\\
 g_{y\phi}&=\frac{r_ba_b(1-\chi^2)}{\Sigma}
          \left(r-\frac{r_sa^2\chi^2}{\Sigma}\right),\notag\\
 g_{\phi\phi}&=\frac{1-\chi^2}{\Sigma}
  \left[(r^2+a^2)^2-a^2(1-\chi^2)\Delta+
                \frac{r_sr_ba^2r^2(1-\chi^2)}{\Sigma}\right].
 \label{eq:killingmetric}
\end{align}
The roots are
\begin{equation}
 r_\pm=\frac{r_s+r_b}{2}\pm
     \sqrt{\frac{(r_s-r_b)^2}{4}-a^2},
 \qquad \Delta=(r-r_+)(r-r_-),\qquad d=r_+-r_-.
 \label{eq:roots}
\end{equation}

The continuous parameters are \(r_b,r_s,a\), subject to the
smoothness condition below for the RTS. We use \(d=r_+-r_-\) for the
separation of the two roots and \(g=|r_b-r_s|\) on both branches.
For the RTS, \(r_b>r_s>0\), \(a=\ii a_r\) with \(a_r\) real, and
\(a_s=a_r\sqrt{r_s/g}\), \(a_b=a_r\sqrt{r_b/g}\). The exterior ends
at a smooth cap at \(r_+\). For the RBS, \(r_s>r_b>0\) and \(a\) is
real. The outer horizon is at \(r_+\) for \(0<|a|<g/2\).
Thus \(a^2<0\) for an RTS and \(a^2>0\) for an RBS.
Changing the sign of \(a_r\) or \(a\), respectively, reverses the
rotation. We choose the positive orientation in the numerical examples.
The null and spatial
degenerate directions at the two endpoints give their respective boundary conditions \cite{Bianchi:2025uis}.

\subsection{The compact circle and its zero mode}

The circle that shrinks at the RTS cap has generator~\cite{Bianchi:2025uis}
\begin{equation}
 \xi=\partial_y+\xi^t\partial_t+\xi^\phi\partial_\phi,\qquad
 \xi^t=\left(\frac{r_s}{r_b}\right)^{3/2}
                 \frac{r_+-r_b}{r_+-r_s},\qquad
 \xi^\phi=-\frac{r_+-r_b}{a_b r_b}.
 \label{eq:cap-generator}
\end{equation}
At \(a_r=0\) we take the continuous limit. In coordinates
\(t'=t-\xi^t y\), \(\phi'=\phi-\xi^\phi y\) and \(y'=y\), we have
\(\xi=\partial_{y'}\). With \(\rho^2=4(r-r_+)\) and
\(\Sigma_+=\Sigma(r_+,\chi)\), eq.~(3.26) of
ref.~\cite{Bianchi:2025uis} gives the leading form of the metric near the cap,
\begin{equation}
 \dd s_5^2\simeq \dd s_{\rm cap}^2+
 \frac{\Sigma_+}{d}\left(\dd\rho^2+
      \frac{\rho^2}{\gamma^2}(\dd y')^2\right),
 \qquad \gamma=\frac{2r_b^{3/2}(r_+-r_s)}{\sqrt{g}\,d}.
 \label{eq:cap-metric}
\end{equation}
Here \(\dd s_{\rm cap}^2\) is the induced metric at \(\rho=0\).
For \(y'\) of period \(2\pi R_y\), the ratio of circumference to
proper radius tends to \(2\pi R_y/\gamma\). Smoothness thus fixes
\(R_y=\gamma\). We choose a rational azimuthal twist with coprime
integers \(|h|<q,\ q>0\), so that
\begin{equation}
 R_y\xi^\phi=-\frac{h}{q},\qquad
 a_r=\frac{h g}{2\sqrt{q^2-h^2}},\qquad
 \xi^t=\left(\frac{r_s}{r_b}\right)^{3/2}
       \frac{q-\sqrt{q^2-h^2}}{q+\sqrt{q^2-h^2}} .
 \label{eq:cap-integers}
\end{equation}

One circuit of the shrinking circle shifts \((t,\phi,y)\) by
\(2\pi R_y(\xi^t,\xi^\phi,1)\). We remove the time shift by the boost
\begin{equation}
 \hat t=\frac{t-\xi^t y}{\sqrt{1-(\xi^t)^2}},
 \qquad
 \hat y=\frac{y-\xi^t t}{\sqrt{1-(\xi^t)^2}} .
 \label{eq:boost}
\end{equation}
In the asymptotic rest frame the generator is
\(\xi=\sqrt{1-(\xi^t)^2}\,\partial_{\hat y}+\xi^\phi\partial_\phi\).
One circuit shifts \((\phi,\hat y)\) by
\(2\pi(-h/q,R_{S^1}/q)\), where \(R_{S^1}=qR_y\sqrt{1-(\xi^t)^2}\).
Requiring \(e^{-\ii\omega t+\ii m\phi+\ii p y}\) to be single-valued
gives the integer \(n_y\) of eq.~(5.3) of ref.~\cite{Bianchi:2025uis}.
Its relation to the asymptotic KK momentum \(\hat p\) follows from
eq.~\eqref{eq:boost},
\begin{equation}
 n_y=R_y(p-\xi^t\omega)-\frac{mh}{q}\in\mathbb Z,
 \qquad
 \hat p=\frac{p-\xi^t\omega}{\sqrt{1-(\xi^t)^2}},
 \qquad
 \hat p R_{S^1}=qn_y+mh .
 \label{eq:identification}
\end{equation}
For the RTS we impose vanishing KK momentum at infinity. Since \(h\) and \(q\)
are coprime, this requires
\begin{equation}
 \boxed{\;\hat p=0,\qquad p=\xi^t\omega,\qquad
 n_y=-\frac{mh}{q}\in\mathbb Z,\qquad q\mid m\;} .
 \label{eq:zero-KK}
\end{equation}
Even at \(\hat p=0\), the wave can have \(n_y\ne0\) around the
shrinking circle. Smoothness of the mode
\(R(r)e^{\ii n_y y'/R_y}\) in the transverse plane requires
\(R\propto\rho^{|n_y|}\propto(r-r_+)^{|n_y|/2}\), as in
eq.~\eqref{eq:cap-end}. The same mode has normalized frequency
\(\hat\omega=\sqrt{1-(\xi^t)^2}\,\omega\). The RBS identification is untwisted, so that \(\xi^t=0\) (section~\ref{sec:rbs}).
\section{QNMs of RTSs}\label{sec:qnm}
\subsection{The wave equation}\label{sec:wave}

For a neutral massless scalar on the RTS, the wave equation
\begin{equation}
 \Box_5\Phi\equiv
 \frac{1}{\sqrt{-\det g}}\partial_\mu
 \left(\sqrt{-\det g}\,g^{\mu\nu}\partial_\nu\Phi\right)=0
 \label{eq:wave}
\end{equation}
separates with the ansatz adapted to the three commuting
isometries~\cite{Bianchi:2025uis}
\begin{equation}
 \Phi=e^{-\ii\omega t+\ii m\phi+\ii p y}S(\chi)R(r),\qquad m\in\mathbb Z .
 \label{eq:wave-ansatz}
\end{equation}
Let \(v\equiv\xi^t\). The zero-KK condition~\eqref{eq:zero-KK}
fixes \(p=v\omega\) and restricts \(m\) to \(q\mathbb Z\).
The asymptotic wave number of the massless field equals the
frequency measured in the rest frame of the circle,
\(k=\hat\omega=\sqrt{1-v^2}\,\omega\).

The angular function obeys the scalar spheroidal equation \cite{Berti:2005gp}
\begin{equation}
 \frac{\dd}{\dd\chi}\left[(1-\chi^2)\frac{\dd S}{\dd\chi}\right]
 +\left[c^2\chi^2-\frac{m^2}{1-\chi^2}\right]S=-A S,\qquad c=ak .
 \label{eq:angular}
\end{equation}
Regularity at \(\chi=\pm1\) selects \(A=A_{\ell m}(c)\), with
\(\ell\geq |m|\) and \(A_{\ell m}(0)=\ell(\ell+1)\).
For real nonzero frequencies, \(c^2=-a_r^2 k^2<0\) for the RTS
with \(a_r>0\) (prolate), whereas \(c^2>0\) for the RBS with real
nonzero \(a\) (oblate). We continue the corresponding eigenvalue
to complex frequencies.

The radial equation takes the form
\begin{subequations}
\begin{gather}
 \Delta R''+(2r-r_s-r_b)R'
 +\left[\frac{\mathcal C(r)}{\Delta}-A\right]R=0 ,
 \label{eq:radial}\\
 \mathcal C(r)=\omega^2 U(r)-2m\omega V(r)+m^2a^2 ,
 \label{eq:C}
\end{gather}
\end{subequations}
where
\begin{align*}
 U(r)&=r^3\big[(r-r_b)-v^2(r-r_s)\big]
 +a^2r\big[r+r_s-v^2(r+r_b)\big]-r_b r_s(a_s-v a_b)^2 ,\\
 V(r)&=a_s r_s(r-r_b)-v a_b r_b(r-r_s).
\end{align*}
The term linear in \(m\omega\) lifts the degeneracy between the two
signs of \(m\). For \(h=0\), \(v=a_r=0\) and
\(\mathcal C/\Delta=\omega^2r^3/(r-r_s)\), recovering the static
equation at \(p=0\)~\cite{Bianchi2023TopStars}.

We put eq.~\eqref{eq:radial} in normal form by writing
\begin{equation}
 \psi''(r)+Q(r,\omega)\psi(r)=0,\qquad
 R(r)=\frac{\psi(r)}{\sqrt{\Delta(r)}} ,
 \label{eq:schrodinger}
\end{equation}
with
\begin{equation}
 Q(r,\omega)=\frac{4\mathcal C(r)-4A_{\ell m}(ak)\Delta+d^2}
                    {4\Delta^2}.
 \label{eq:normal}
\end{equation}
The boundary conditions apply to \(R\). The last term in the numerator
arises from removing \(R'\). Dropping it and setting \(A=K^2\) gives the
squared radial momentum of a null ray with separation constant
\(K^2\)~\cite{Bianchi:2025uis}.

For the full wave potential at real positive \(\omega\), two turning
points coalesce when
\begin{equation}
 Q(r_c,\omega_c)=0,\qquad
 \partial_r Q(r_c,\omega_c)=0,\qquad r_c>r_+ .
 \label{eq:wave-critical}
\end{equation}
For a static TS one can solve for \(\omega_c\) and \(p_c\)
at fixed \(r_c\)~\cite{Bianchi2023TopStars}. Here \(p_c=v\omega_c\)
and \(A_{\ell m}\) depends on \(\omega_c\).

For the modes with \(|n_y|=1\) the critical equations simplify.
Equations~\eqref{eq:cap-generator} and~\eqref{eq:cap-integers} imply
\(U(r_+)=V(r_+)=0\) and \(m^2a^2=-n_y^2d^2/4\).
The double pole in \(Q\) then cancels. With
\(F(r)=U(r)/(r-r_+)\) and \(V_1=V'(r)=a_s r_s-v a_b r_b\),
\[
 Q(r,\omega)=
 \frac{\omega^2 F(r)-2mV_1\omega-(r-r_-)A_{\ell m}(ak)}
      {(r-r_+)(r-r_-)^2} .
\]
The numerator and its derivative vanish simultaneously for
\begin{equation}
 \omega_c=\frac{2mV_1}{F(r_c)-(r_c-r_-)F'(r_c)},\qquad
 A_{\ell m}\big(a\sqrt{1-v^2}\,\omega_c\big)=\omega_c^2 F'(r_c) .
 \label{eq:wave-crit-solution}
\end{equation}
The second relation selects \(r_c\) for a given angular mode.
This double zero depends on the full wave equation, including the
term \(d^2/(4\Delta^2)\) in eq.~\eqref{eq:normal}. It therefore
need not coincide with a circular null orbit.

\needspace{12\baselineskip}
\begin{figure}[!htbp]
 \centering
 \includegraphics[width=\linewidth]{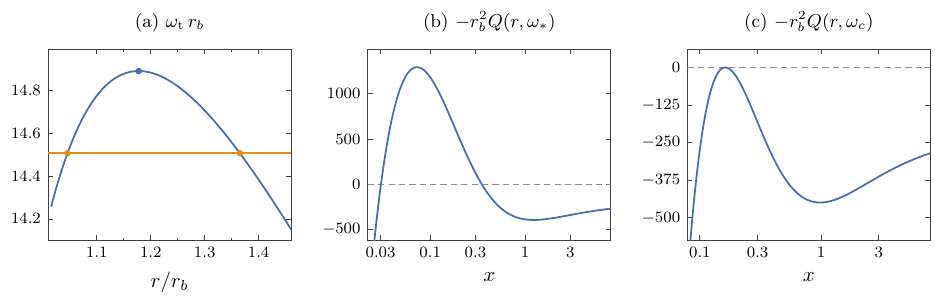}
 \caption{Radial wave potential for \(\baseRTS\), \(\ell=30\),
 \(m=2\) and \(\hat p=0\). (a) The positive root \(\omega_{\rm t}(r)\)
 of \(Q(r,\omega)=0\) (blue) and the real part \(\omega_*\) of the
 fundamental mode (orange). (b) The barrier at \(\omega_*\).
 (c) The double zero at \(\omega_c\). In (b) and (c),
 \(x=(r-r_+)/r_b\).}
 \label{fig:wave}
\end{figure}

Consider the \(\ell=30\), \(m=2\) sector in figure~\ref{fig:wave},
for which \(n_y=-1\). We determine \(A_{\ell m}\) at each real frequency
from eq.~\eqref{eq:angular}. The horizontal line at
\(\omega_*r_b\simeq14.50586\) intersects the turning curve at
\(r_1/r_b\simeq1.04573\) and \(r_2/r_b\simeq1.36527\).
Between these radii \(Q<0\). Waves can therefore be trapped between
the regular cap and the barrier, leaking out to infinity.
As the frequency increases, the two zeros merge at
\(r_c/r_b\simeq1.17767\), \(\omega_c r_b\simeq14.88933\).
Above this maximum the barrier disappears.

\subsection{Numerical computation of QNMs}

A QNM is regular at the cap and purely outgoing at
infinity. For the time dependence in eq.~\eqref{eq:wave-ansatz},
a damped mode has \(\ImPart\omega<0\). We denote the regular Frobenius exponent at the cap by
\(\alpha=|n_y|/2\) and the coefficient of the logarithmic phase at
infinity by \(\eta=2G_4\mathcal M\hat\omega\).
Here \(G_4\) is the four-dimensional Newton constant and
\(\mathcal M\) is the ADM mass in the asymptotic rest frame
\cite{Bianchi:2026lwm},
\[
 G_4\mathcal M=\frac{2r_s+r_b-v^2(r_s+2r_b)}{4(1-v^2)} .
\]
The corresponding local solutions of eq.~\eqref{eq:radial} have the expansions
\begin{align}
 R_{\rm cap}
   &=(r-r_+)^\alpha\sum_{j=0}^{\infty}b_j(r-r_+)^j ,
 & \alpha&=\frac{|n_y|}{2},\label{eq:cap-end}\\
 R_{\rm up}
   &\sim e^{\ii kr}r^{-1+\ii\eta}
                   \sum_{j=0}^{\infty}\frac{d_j}{r^j},
 & \eta&=\frac{[r_b+2r_s-(2r_b+r_s)v^2]\omega}
                    {2\sqrt{1-v^2}} .
 \label{eq:far-end}
\end{align}
For \(n_y=0\), regularity selects the solution without a logarithm.
We continue the outgoing solution from positive real \(\omega\).
For the real-axis integrations in this section and the tidal response we use the angular
series through \(c^6\) in appendix~\ref{app:angular}. In Leaver's
method we solve for \(A\) and \(\omega\) simultaneously.

\subsubsection{Direct integration}
\begin{figure}[!htbp]
 \centering
 \includegraphics[width=\linewidth]{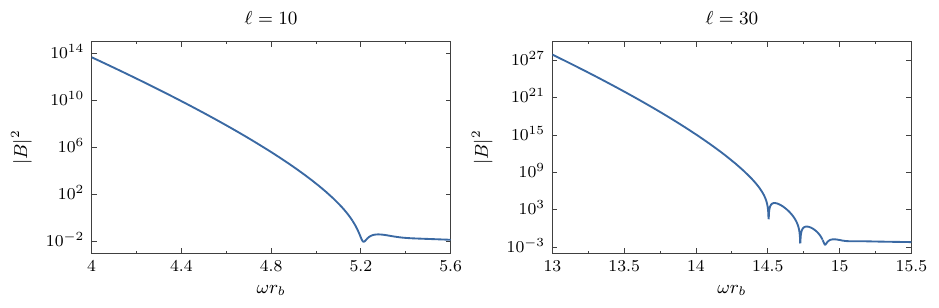}
 \caption{Real-frequency direct-integration residuals for \(\baseRTS\),
 \(m=2\) and \(\hat p=0\). Left \(\ell=10\). Right \(\ell=30\).
 The vertical axes show \(|W|^2\) on a logarithmic scale.
}
 \label{fig:wronskian}
\end{figure}

We generate Frobenius data from eq.~\eqref{eq:cap-end} and
asymptotic data from eq.~\eqref{eq:far-end}. We integrate the two
solutions to a matching radius \(r_E\), where their Wronskian is
\begin{equation}
 W(\omega,\ell)=\left[
 \psi_{\rm cap}\psi'_{\rm up}-\psi_{\rm up}\psi'_{\rm cap}
 \right]_{r_E}.
 \label{eq:wronskian}
\end{equation}
The Wronskian is independent of \(r_E\). Its normalization depends on the endpoint
data. We start the integrations at
\(r-r_+=10^{-3}\) and \(r_\infty=30\), with \(r_E=5\).
Dips of \(|W|^2\) in figure~\ref{fig:wronskian} provide seeds
for the complex equation \(W=0\). We extract the width from the complex root. The real-frequency
resolution determines how accurately the trough supplies its seed.

\subsubsection{Leaver's method}
Set \(z_L=(r-r_+)/(r-r_-)\). The ansatz
\begin{equation}
 R=e^{\ii kr}(r-r_+)^\alpha(r-r_-)^\beta
     \sum_{n=0}^{\infty}u_n z_L^n,\qquad
 \beta=-1-\alpha+\ii\eta
 \label{eq:leaver-ansatz}
\end{equation}
factors out the same endpoint behaviors. Substitution into the
radial equation gives
\begin{align}
 a_nu_{n+1}+b_nu_n+c_nu_{n-1}&=0,\qquad u_{-1}=0,\notag\\
 a_n&=(n+1)(n+1+2\alpha),\notag\\
 b_n&=-2n^2+2n(\beta-\alpha+\ii kd)-A\notag\\
 &\quad+(2\alpha+1)(\alpha+\beta+\ii kd)+
                       \frac{\mathcal C'(r_+)}{d},\notag\\
 c_n&=(n-1-\beta)^2+\frac{\mathcal C(r_-)}{d^2}.
 \label{eq:leaver-recurrence}
\end{align}
This uses \(\alpha^2+\mathcal C(r_+)/d^2=0\).
The minimal solution satisfies a CF condition. After inversion
at \(N\) it reads
\begin{equation}
 b_N-\cfrac{a_{N-1}c_N}{b_{N-1}-
              \cfrac{a_{N-2}c_{N-1}}{b_{N-2}-\cdots}}
    -\cfrac{a_Nc_{N+1}}{b_{N+1}-
              \cfrac{a_{N+1}c_{N+2}}{b_{N+2}-\cdots}}=0 .
 \label{eq:leaver}
\end{equation}
For \(N=0\) only the second fraction is present. We solve this
equation together with the angular CF on the chosen
\((\ell,m)\) branch \cite{Leaver1985,Bianchi2023TopStars}.
\(N\) is a numerical inversion index. The overtone labels used
in the tables order the displayed roots of a sequence.

\begin{figure}[!htbp]
 \centering
 \includegraphics[width=.68\linewidth]{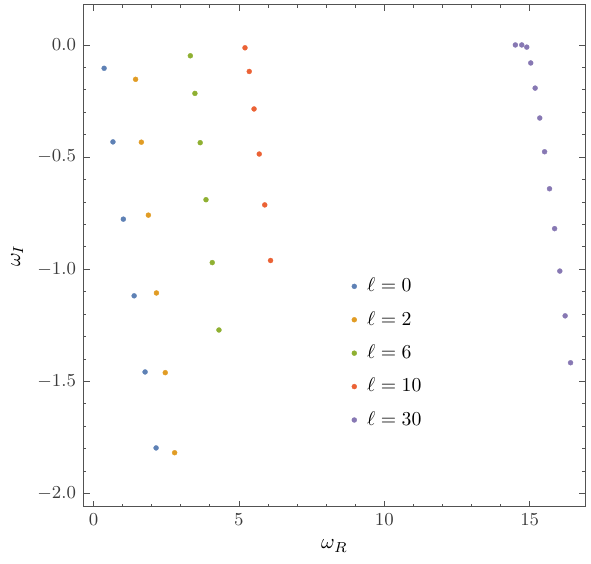}
 \caption{QNMs of the RTS for
 \(\baseRTS\) and \(\hat p=0\). We take \(m=0\) for \(\ell=0\)
 and \(m=2\) otherwise. Frequencies are in units of \(r_b^{-1}\).}
 \label{fig:spectrum}
\end{figure}

Figure~\ref{fig:spectrum} shows the complex frequencies
\(\omega=\omega_R+\ii\omega_I\) for five multipoles at \(r_s/r_b=4/5\).
For \(\ell=30\), the first two poles lie very close to the real axis.
The next pole has \(\omega_R r_b=14.89811\), just above the
barrier threshold of figure~\ref{fig:wave}, and
\(-\omega_I r_b=9.68\times10^{-3}\).
Appendix~\ref{app:modes} lists the spectrum and selected
direct-integration checks.

For comparison with table~3 of ref.~\cite{Bianchi:2026lwm}, we use
the dimensionless frequency
\(G_4\mathcal M\hat\omega=(G_4\mathcal M/r_b)\sqrt{1-v^2}\,(\omega r_b)\).
At \((h,q)=(1,2)\) and \(r_b/r_s\in\{1.2,1.7\}\), all ten
fundamental frequencies agree with the values quoted there to the
displayed precision.

\FloatBarrier

\section{qSW curves for RTSs}
\label{sec:sw}
\subsection{Gauge--gravity dictionary}
\label{sec:dictionary}

The radial equation is a CHE with regular
singularities at \(r_\pm\) and an irregular singularity at infinity.
In the NS limit \(\epsilon_1=\hbar=1\),
\(\epsilon_2=0\), it is associated with the \(SU(2)\) qSW
curve with \((N_L,N_R)=(1,2)\) fundamental masses
\cite{Bianchi2023TopStars,Aminov:2020yma}. For details see
ref.~\cite{Bianchi:2021mft}. To see the correspondence, let
\begin{equation}
 z=\frac{r-r_+}{d},\qquad
 R=\frac{\Psi(z)}{\sqrt{z(z+1)}},\qquad D=z\partial_z .
 \label{eq:heun-z}
\end{equation}
The operator for the qSW curve is
\begin{equation}
 [\Lambda z^2 P_L(D+\tfrac12)+zP(D)+P_R(D-\tfrac12)] f(z)=0 ,
 \label{eq:curve}
\end{equation}
where
\begin{equation}
 \begin{gathered}
 P_L(x)=x-m_3,\qquad P_R(x)=(x-m_1)(x-m_2),\\
 P(x)=x^2-u+\Lambda(x+\tfrac12-m_1-m_2-m_3).
 \end{gathered}
 \label{eq:gauge-polynomials}
\end{equation}
Writing \(f=e^{-\Lambda z/2}z^{(m_1+m_2)/2}
(1+z)^{-(1+m_1+m_2)/2}\Psi\) gives
\begin{align}
 \Psi''+Q_{\rm H}(z)\Psi&=0,\notag\\
 Q_{\rm H}(z)&=-\frac{\Lambda^2}{4}
   +\frac{1-(m_1-m_2)^2}{4z^2}
   +\frac{1-(m_1+m_2)^2}{4(1+z)^2}
   -\frac{m_3\Lambda}{z}\notag\\
 &\quad-\frac{1+4u-2(m_1^2+m_2^2)+2\Lambda(m_1+m_2-1)}
                {4z(1+z)}.
 \label{eq:heun}
\end{align}
At \(\Lambda=0\) the large-\(z\) indices are
\(\tfrac12\pm\sqrt u\), which fixes the sign of the accessory term.

Matching this potential to \(d^2Q(r,\omega)\) in eq.~\eqref{eq:normal}
at \(p=\xi^t\omega\) gives the RTS dictionary. With \(X=r_+-r_b\) and
\(\tau=(r_+-r_b)/(r_+-r_s)\), it is
\begin{align}
 \Lambda&=-2\ii d k,\qquad
 (m_1,m_2)=(|n_y|/2-b,-|n_y|/2-b),\notag\\
 b&=\frac{(1-\tau)r_s^{3/2}\omega}{\sqrt{r_b-r_s}}
       -\frac{mh}{2q},
 & m_3&=-\ii\eta,\notag\\
 u&=A+\tfrac14-(3r_s^2-3r_sX+X^2)\omega^2
                    +\frac{\Lambda}{2}(1-m_1-m_2)\notag\\
 &\quad+\left[r_b^2+r_br_s+r_s^2-(r_b+2r_s)X+X^2\right]
                                 (\xi^t\omega)^2 .
 \label{eq:dictionary}
\end{align}
In the notation of ref.~\cite{Bianchi:2026lwm},
\(k=\hat\omega\) and \(b=\kappa-mh/(2q)\), where
\(\kappa=\omega r_s^{3/2}\sqrt{r_b-r_s}/(r_+-r_s)\).
The cap exponent follows from \(m_1-m_2=|n_y|\). The coupling
\(\Lambda\) is distinct from the integer \(q\) in
eq.~\eqref{eq:cap-integers}. In the static limit \(h=0\), one
has \(X=\xi^t=0\), \(m_1=m_2=-r_s^{3/2}\omega/\sqrt{r_b-r_s}\),
and \(\Lambda=-2\ii(r_b-r_s)\omega\). This recovers the static dictionary for \(\hat p=0\) \cite{Bianchi2023TopStars}.

\subsection{The quantum periods}
\label{sec:periods}

Expanding \(f(z)=\sum_{x\in c_0+\mathbb Z}Y(x)z^x\) in
eq.~\eqref{eq:curve} turns the differential operator into a
three-term difference equation. With
\(M(x)=P_L(x-\tfrac12)P_R(x-\tfrac12)\) and
\(\widetilde y(x)=-P_R(x+\tfrac12)Y(x+1)/Y(x)\), it reads
\begin{equation}
 \widetilde y(x)\widetilde y(x-1)-P(x)\widetilde y(x-1)
                                      +\Lambda M(x)=0 .
 \label{eq:sw-difference}
\end{equation}
The characteristic exponent \(\asw\), equal to \(c_0\) modulo integers,
is determined by
\begin{equation}
 \mathrm{CF}(\asw;\omega)=P(\asw)-
 \frac{\Lambda M(\asw+1)}{P(\asw+1)-
       \dfrac{\Lambda M(\asw+2)}{P(\asw+2)-\cdots}}
 -\frac{\Lambda M(\asw)}{P(\asw-1)-
       \dfrac{\Lambda M(\asw-1)}{P(\asw-2)-\cdots}} .
 \label{eq:period-CF}
\end{equation}
The fundamental cycle $\asw$ is computed perturbatively in small $\Lambda$ imposing $ \mathrm{CF}(\asw;\omega)=0$. The period branch used below tends
to \(+\sqrt u\) as \(\Lambda\) is removed.

Expansion at fixed \(\asw\) gives
\begin{equation}
 u=\asw^2+\sum_{s\geq1}u_s(\asw)\Lambda^s,\qquad
 u_1=\frac{1-m_1-m_2-m_3}{2}
                 -\frac{2m_1m_2m_3}{4\asw^2-1}.
 \label{eq:Matone-series}
\end{equation}
In particular,
\begin{equation}
 u_2=\frac{1}{128(\asw^2-1)}
 \left[4\asw^2-5+4\sum_i m_i^2-
 \frac{48\sum_{i<k}m_i^2m_k^2}{4\asw^2-1}
 +\frac{64(20\asw^2+7)m_1^2m_2^2m_3^2}{(4\asw^2-1)^3}\right].
 \label{eq:sw-u2}
\end{equation}
Keeping the first three levels of each tail in
eq.~\eqref{eq:period-CF} suffices to compute \(u_3\). The inverse
series starts at
\begin{equation}
 \asw(u,\Lambda)=\sqrt u
       -\frac{u_1(\sqrt u)}{2\sqrt u}\Lambda+O(\Lambda^2).
 \label{eq:sw-a}
\end{equation}
The approximation \(\mathrm{SW}_3\) retains this inverse series
through \(\Lambda^3\). The quantum Matone relation~\cite{Matone:1995rx,Flume:2004rp} fixes the tree and
instanton terms of the prepotential,
\begin{equation}
 \mathcal F=\mathcal F_{\rm tree}+\mathcal F_{\rm 1-loop}
                         +\mathcal F_{\rm inst},\qquad
 \mathcal F_{\rm tree}=-\asw^2\log\Lambda,\qquad
 \mathcal F_{\rm inst}^{[3]}=-\sum_{s=1}^3 \frac{u_s(\asw)}{s}\Lambda^s .
 \label{eq:prepotential}
\end{equation}
The derivative defining the dual period
\(-\partial_{\asw}\mathcal F/(2\pi\ii)\) holds \(\Lambda\) and the
masses fixed \cite{Bianchi2023TopStars}.

\subsection{QNMs from qSW periods}
\label{sec:qsw-modes}

For a wave regular at the cap and outgoing at infinity, the one-loop factor is
\begin{equation}
 G_{\rm out}(\asw)=
 \frac{\Gamma(1+2\asw)^2}{\Gamma(1-2\asw)^2}
 \prod_{i=1}^{3}
    \frac{\Gamma(\tfrac12+\mu_i-\asw)}{\Gamma(\tfrac12+\mu_i+\asw)} ,
 \qquad (\mu_1,\mu_2,\mu_3)=(m_1,-m_2,m_3).
 \label{eq:outgoing-Gamma}
\end{equation}
The connection formula between the solution regular at the cap
and the two independent solutions in the overlap region contains Gamma
functions with arguments \(\tfrac12+|n_y|/2-b\pm\asw\) and
\(\tfrac12+|n_y|/2+b\pm\asw\).
Only the connection coefficient uses \(-m_2\). The polynomials
in eq.~\eqref{eq:gauge-polynomials} and the \(u_s\) retain \(m_2\).
With these boundary conditions, the dual period at third instanton
order is
\begin{equation}
 2\pi\ii\mathcal D_{\rm out}=
   2\asw\log\Lambda-\log G_{\rm out}(\asw)
                       -\partial_{\asw}\mathcal F_{\rm inst}^{[3]} .
 \label{eq:dual-period}
\end{equation}
Exponentiating the phase condition \(\mathcal D_{\rm out}\in\mathbb Z\)
gives the outgoing spectral equation
\begin{equation}
 \Sigma_{\rm SW}(\omega)=
  \Lambda^{2\asw}-G_{\rm out}(\asw)
      \exp\bigl[\partial_{\asw}\mathcal F_{\rm inst}^{[3]}\bigr]=0 ,
 \qquad \asw=\asw(u,\Lambda).
 \label{eq:qsw-outgoing}
\end{equation}
The outgoing condition~\eqref{eq:far-end} fixes the branch of
\(\log\Lambda\) by continuation from \(\arg\Lambda=-\pi/2\) at
real \(\omega>0\). The Gamma ratio and the instanton correction both
enter the quantization condition~\cite{Bianchi2023TopStars,Cipriani:2024ygw}.

More generally, we denote by \(\mathrm{SW}_J\) the approximation in
which we expand \(\asw(u,\Lambda)\) through \(\Lambda^J\) and replace
\(\mathcal F_{\rm inst}^{[3]}\) in
eqs.~\eqref{eq:dual-period} and~\eqref{eq:qsw-outgoing} by
\(\mathcal F_{\rm inst}^{[J]}=-\sum_{s=1}^{J}u_s(\asw)\Lambda^s/s\).
In section~\ref{sec:rbs-ne} we use \(J=4\) with the parameters that
select the ingoing solution at the RBS horizon.

\subsection{Tidal Love numbers}\label{sec:love}

The solution regular at the cap also determines the scalar TLNs of the RTS.
We compare the poles of the dynamical TLN with the real parts of the QNM
frequencies obtained by direct integration in section~\ref{sec:qnm}.
At \(\omega=0\), eq.~\eqref{eq:zero-KK} gives \(p=0\) with
\(n_y=-mh/q\) fixed. Setting \(x_s=1+2z\) and \(\nu=|n_y|\) in
eq.~\eqref{eq:radial} gives
\begin{equation}
 \frac{\dd}{\dd x_s}
 \left[(x_s^2-1)\frac{\dd R}{\dd x_s}\right]
  -\left[\ell(\ell+1)+\frac{\nu^2}{x_s^2-1}\right]R=0 .
 \label{eq:static-love}
\end{equation}
For integer \(\ell\geq\nu\) the regular solution is
\(P_\ell^{-\nu}(x_s)\propto
(x_s^2-1)^{\nu/2}\partial_{x_s}^{\nu}P_\ell(x_s)\).
At large \(x_s\) it contains only the source \(x_s^\ell\) and its
even inverse-power corrections. The independent \(x_s^{-\ell-1}\)
branch is absent, so the static scalar TLN vanishes in this
basis~\cite{Bianchi2023TopStars}.

With the masses of eq.~\eqref{eq:dictionary}, the dynamical TLN
is defined by the ratio of response to source~\cite{DiRusso2024Tidal},
\begin{equation}
 \mathcal L_{\ell m}(\omega)=
 \left(\frac{d}{r_b}\right)^{2\asw}
 \frac{\Gamma(-2\asw)\Gamma(\tfrac12+m_1+\asw)
                      \Gamma(\tfrac12-m_2+\asw)}
      {\Gamma(2\asw)\Gamma(\tfrac12+m_1-\asw)
                      \Gamma(\tfrac12-m_2-\asw)} .
 \label{eq:love}
\end{equation}
At \(\Lambda=0\) the source and response scale as \(z^{-1/2+\asw}\)
and \(z^{-1/2-\asw}\), respectively. The prefactor converts their
coefficient ratio to units of \(r_b\). We continue the period in
eq.~\eqref{eq:period-CF} from \(+\sqrt u\). 
The factor \(\Gamma(\tfrac12+m_1+\asw)\) has poles at
\(\tfrac12+m_1+\asw=-n\) for \(n=0,1,\ldots\). To compare these
candidate resonances with the outgoing modes, we define
\begin{equation}
 \Sigma_{\rm TLN}(\omega;n)=
 \mathrm{CF}_{100}(\asw_\star;\omega),\qquad
 \asw_\star=-n-\tfrac12-m_1,\qquad
 \Sigma_{\rm QNM}(\omega)=W(\omega,\ell).
 \label{eq:tidal-residuals}
\end{equation}
We keep 100 levels in each tail of eq.~\eqref{eq:period-CF}. Both
the CF and the Wronskian~\eqref{eq:wronskian} use \(p=\xi^t\omega\)
and \(A_{\ell m}(ak)\) through \(c^6\) as in eq.~\eqref{eq:angular-c6}.

\begin{figure}[!htbp]
 \centering
 \includegraphics[width=\linewidth]{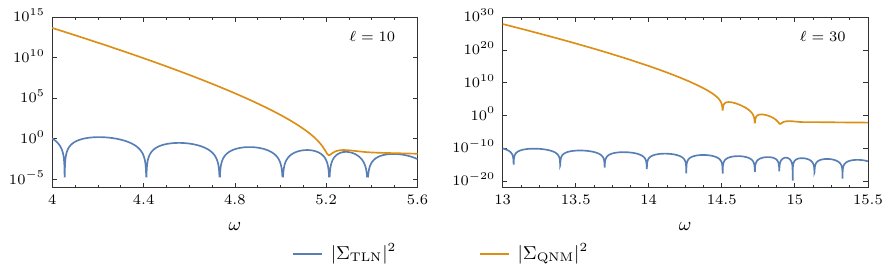}
 \caption{Real-frequency scans at \(\baseRTS\), \(m=2\) and \(\hat p=0\).
 The panels show \(\lvert\Sigma_{\rm TLN}(\omega;0)\rvert^2\) (blue)
 and \(\lvert\Sigma_{\rm QNM}(\omega)\rvert^2\) (orange) for \(\ell=10\)
 (left) and \(\ell=30\) (right).}
 \label{fig:tln-qnm}
\end{figure}

Even at \(n=0\) the blue curves in figure~\ref{fig:tln-qnm} have
several minima. The period equation admits \(\pm\asw+j\), \(j\in\mathbb Z\).
We follow \(\asw\) from low frequency through the upper half-plane and
require a vanishing source with a finite, nonzero response.

\begin{table}[!htbp]
 \centering\small
 \renewcommand{\arraystretch}{1.12}
 \setlength{\tabcolsep}{7pt}
 \begin{tabular}{ccc}
 \toprule
 \(n\) & \(\RePart(\omega_{\rm CF}r_b)\)
       & \(\RePart(\omega_{\rm num}^{\rm QNM}r_b)\)\\
 \midrule
 \(0\) & \(14.505858445\) & \(14.505858547\)\\
 \(1\) & \(14.726355210\) & \(14.726316683\)\\
 \(2\) & \(14.893420248\) & \(14.898107970\)\\
 \(3\) & \(14.985211834\) (zero) & \(15.034723715\)\\
 \bottomrule
 \end{tabular}
 \caption{Tidal candidates and direct-integration QNMs for the massless
 scalar at \(\baseRTS\), \(\ell=30\), \(m=2\) and \(\hat p=0\).
 The index \(n\) labels each sequence independently. The last tidal entry is a zero of the response.}
 \label{tab:tidal}
\end{table}

Refining the CF roots in table~\ref{tab:tidal} at
72-digit working precision shifts their real parts by less than \(3.1\times10^{-7}\).
The first three give poles of the continued ratio~\eqref{eq:love}.
For \(n=3\), near \(\omega r_b=14.985212\), we find \(\asw=36-\asw_\star\), so
\(\tfrac12+m_1-\asw=-39\). The Gamma pole is then in the denominator
and the response vanishes.

For the two trapped modes the tidal poles lie within \(4\times10^{-5}\)
of the real parts of the QNM frequencies. At \(n=2\) the real part
exceeds the barrier threshold in figure~\ref{fig:wave}. The separation
grows to \(4.7\times10^{-3}\) and the damping rate reaches
\(-\ImPart(\omega r_b)\simeq9.7\times10^{-3}\) (table~\ref{tab:app-di}).
The agreement for the first two resonances concerns their positions.
Their lifetimes follow from the imaginary parts of the complex zeros
of \(W\).

At these frequencies \(\lvert\Lambda\rvert\simeq6.7\)--\(6.9\), well
outside the small-coupling regime. The comparison thus probes the
analytic continuation of the tidal ratio. At real frequency the cap
carries no flux, so the incident and reflected fluxes at infinity balance.
\FloatBarrier

\section{QNMs and scattering by RBSs}
\label{sec:rbs}
\subsection{Zero KK momentum and ingoing radiation}

For the RBS we use the untwisted compactification
\(y\sim y+2\pi R_y\) at infinity. Its time shift is
\(\xi^t=0\), so the same condition \(\hat p=0\) gives
\(p=\xi^t\omega=0\). The azimuthal number is any allowed
integer \(m\) for the chosen angular mode. On the RBS
branch, \(a\) is real and
\begin{equation}
 a_s=a\sqrt{\frac{r_s}{r_s-r_b}},\qquad
 a_b=a\sqrt{\frac{r_b}{r_s-r_b}},\qquad 0<|a|<\frac{r_s-r_b}{2}.
 \label{eq:rbs-spin}
\end{equation}
The separated scalar equation is
eqs.~\eqref{eq:angular}--\eqref{eq:normal} with \(\xi^t=0\).
The Killing generator of the future horizon gives the co-rotating
frequency \(\widetilde\omega=\omega-m\Omega_H\) in this sector, where
\begin{equation}
 \kappa_H=\frac{\sqrt{r_s-r_b}\,d}{2r_s^{3/2}(r_+-r_b)},
 \qquad
 \Omega_H=\frac{r_s-r_+}{a_s r_s}.
 \label{eq:horizon}
\end{equation}
A possible translation of the horizon generator along \(y\)
drops out when \(p=\xi^t\omega=0\).
The endpoint conditions are
\begin{equation}
 R_{\rm in}\sim(r-r_+)^{-\ii\widetilde\omega/(2\kappa_H)},
 \qquad R_{\rm up}\sim e^{\ii\omega r}
                 r^{-1+\ii(r_b+2r_s)\omega/2}.
 \label{eq:RBS-boundaries}
\end{equation}
They select a purely ingoing wave at the horizon and an outgoing
wave at infinity \cite{Bianchi:2025uis}.

For real frequencies the current
\(\mathcal J_r=\Delta(R^*R'-RR'^*)/(2\ii)\) is conserved.
For scattering with the incident amplitude set to unity and
with flux-compatible normalizations, one obtains
\begin{equation}
 |\mathcal R_{\rm sc}|^2=1-
              \frac{\widetilde\omega}{\omega}|\mathcal T_{\rm sc}|^2.
 \label{eq:rbs-flux}
\end{equation}
The horizon flux changes sign at \(\omega=m\Omega_H\). We study
the QNM frequencies near this threshold in
section~\ref{sec:rbs-ne} and the amplification of an incident wave
in section~\ref{sec:rbs-amp}. The axisymmetric modes in
section~\ref{sec:rbs-prompt} have \(m=0\) and no superradiant interval.

\subsection{Near-extremal and near-superradiant modes}
\label{sec:rbs-ne}

We apply the overlap matching of ref.~\cite{Cipriani:2024ygw}
to the neutral, co-rotating sector of the RBS. Let \(g=r_s-r_b\)
and \(\epsilon=d/g\). For fixed \(g>0\), the horizons coalesce as
\(a\to g/2\) and \(\epsilon\to0^+\). The rotational superradiant
threshold and its limit at fixed \(g\) are
\begin{equation}
 \omega_{\rm SR}=m\Omega_H
   =\frac{2ma\sqrt g}{r_s^{3/2}(g+d)},\qquad
 \omega_0=\lim_{d\to0}\omega_{\rm SR}
   =\frac{m\sqrt g}{r_s^{3/2}}.
 \label{eq:rbs-ne-threshold}
\end{equation}
We seek frequencies with detuning of order \(\kappa_H\).
This keeps the horizon index finite as the two radial roots coalesce.

To fix the RBS dictionary, let \(z=(r-r_+)/d\),
\(Y=r_s-r_+\), and
\(\beta_\pm=[r_s^{3/2}(r_\pm-r_b)\omega/\sqrt g-am]/d\).
At \(p=0\), the signed RBS dictionary is
\begin{align}
 \Lambda&=2\ii d\omega,\qquad
 m_3=\frac{\ii}{2}(r_b+2r_s)\omega,\qquad
 m_1=\ii(\beta_++\beta_-),\qquad m_2=-\ii(\beta_+-\beta_-),
 \notag\\
 \bar u&=A+\tfrac14-
 \left[r_b^2+r_br_s+r_s^2+(r_s+2r_b)Y+Y^2\right]\omega^2,
 \qquad
 u=\bar u+\frac{\Lambda}{2}(1-m_1-m_2).
 \label{eq:rbs-dictionary}
\end{align}
The mass signs are continued from the real interval with
\(\beta_-<0\) and \(\beta_+>|\beta_-|\).
The resulting horizon behavior \(R\sim z^{(m_2-m_1)/2}
=z^{-\ii\beta_+}\) agrees with eq.~\eqref{eq:RBS-boundaries}.

The near and far solutions have common powers \(z^{1/2\pm s}\)
in the overlap \(1\ll z\ll|\Lambda|^{-1}\), where \(s=\sqrt{\bar u}\).
In terms of the normal-form field of eq.~\eqref{eq:heun-z}, the
horizon-ingoing and infinity-outgoing approximations are
\begin{align}
 \Psi_{\rm N}&\propto
 z^{(1-m_1+m_2)/2}(1+z)^{(1+m_1+m_2)/2}
 {}_2F_1\bigl(\tfrac12+m_2-s,\tfrac12+m_2+s;1-m_1+m_2;-z\bigr),
 \notag\\
 \Psi_{\rm F}&\propto
 e^{\Lambda z/2}z^{1/2+s}
 U\bigl(\tfrac12-m_3+s,1+2s,-\Lambda z\bigr).
 \label{eq:rbs-near-far}
\end{align}
Let \(s_0\) be the limiting value of \(s\) on the positive branch.
For nondegenerate powers with \(\RePart(s_0)>0\), matching at
leading order sets the coefficient of \(z^{1/2+s_0}\) in
\(\Psi_{\rm N}\) to zero. Its inverse Gamma factor gives
\(\tfrac12-m_1+s_0=-n\). The other near-region Gamma argument
\(\tfrac12+m_2+s_0\) tends to \(\tfrac12+s_0-\ii m\).
The resulting first-order matching frequency at fixed \(g\) is
\begin{align}
 s_0&=\left[A_0+\tfrac14-
 \frac{(r_b^2+4r_br_s+7r_s^2)\omega_0^2}{4}\right]^{1/2},
 \qquad A_0=A_{\ell m}\bigl((g/2)\omega_0\bigr),
 \notag\\
 \omega_{\rm match}
 &=\omega_0-\ii\,\frac{d}{r_s^{3/2}\sqrt g}
                    \left(n+\tfrac12+s_0\right),
 \qquad n=0,1,\ldots .
 \label{eq:rbs-ne-match}
\end{align}
Here \(A_{\ell m}\) is evaluated with the spheroidal parameter
\(a\omega\). The leading real parts therefore accumulate at
\(\omega_0\), and the damping is linear in \(d\).

For the qSW calculation, we use the equivalent parameters
\begin{align}
 \Lambda_{\rm out}&=-\Lambda,\qquad
 (m_{1,\rm out},m_{2,\rm out},m_{3,\rm out})=(m_2,m_1,-m_3),\notag\\
 u_{\rm out}&=\bar u-\frac{\Lambda}{2}(1-m_1-m_2).
 \label{eq:rbs-ne-outgoing}
\end{align}
These replacements preserve the normal potential
in eq.~\eqref{eq:heun} and give the ingoing power
\(z^{(m_{1,\rm out}-m_{2,\rm out})/2}\). The overlap condition is
\(\Lambda_{\rm out}^{2s}=G_{\rm out}(s)\) in the transformed masses.
We use eq.~\eqref{eq:qsw-outgoing} with these parameters and the
\(J=4\) truncation defined in section~\ref{sec:qsw-modes}.
We continue the phase of \(\Lambda_{\rm out}=-2\ii d\omega\)
from positive real \(\omega\).
We determine \(A_{\ell m}(a\omega)\) along the same spheroidal branch
in \(\mathrm{SW}_4\) and in the Leaver calculation.

Tables~\ref{tab:rbs-ne0} and \ref{tab:rbs-ne1} fix \(r_s=1\),
\(\ell=m=2\) and \(2a/g=0.9998\), giving \(\epsilon\simeq0.020\)
at each \(r_b\). Thus the sequence varies \(g\) at fixed \(\epsilon\),
whereas eq.~\eqref{eq:rbs-ne-match} was derived at fixed \(g\).
For each pair \((r_b,n)\) we evaluate the matching formula anew and
use its complex value as the initial guess for each solver separately.
We report the absolute difference
\(\Delta W=r_s|\omega_{\rm Leaver}-\omega_{\rm SW_4}|\)
before rounding.

\begin{table}[!htbp]
 \centering\footnotesize
 \setlength{\tabcolsep}{3pt}
 \begin{tabular}{ccccc}
 \toprule
 \(r_b\) & \(\omega_{\rm match}\) & Leaver & \(\mathrm{SW}_4\) & \(\Delta W\)\\
 \midrule
 \(0.9\) & \(0.63245553-0.01745666\,\ii\) & \(0.63241900-0.01745851\,\ii\) & \(0.63241900-0.01745851\,\ii\) & \(1.38\times 10^{-16}\) \\
 \(0.95\) & \(0.44721360-0.01287954\,\ii\) & \(0.44715610-0.01288021\,\ii\) & \(0.44715610-0.01288021\,\ii\) & \(2.07\times 10^{-17}\) \\
 \(0.99\) & \(0.20000000-0.00595171\,\ii\) & \(0.19996287-0.00595177\,\ii\) & \(0.19996287-0.00595177\,\ii\) & \(7.63\times 10^{-19}\) \\
 \(0.999\) & \(0.06324555-0.00189575\,\ii\) & \(0.06323300-0.00189576\,\ii\) & \(0.06323300-0.00189576\,\ii\) & \(5.10\times 10^{-20}\) \\
 \bottomrule
 \end{tabular}
 \caption{Near-extremal RBS fundamental frequencies at \(r_s=1\),
 \(2a/(1-r_b)=0.9998\), \(\ell=m=2\), \(n=0\) and \(\hat p=0\).}
 \label{tab:rbs-ne0}
\end{table}

\begin{table}[!htbp]
 \centering\footnotesize
 \setlength{\tabcolsep}{3pt}
 \begin{tabular}{ccccc}
 \toprule
 \(r_b\) & \(\omega_{\rm match}\) & Leaver & \(\mathrm{SW}_4\) & \(\Delta W\)\\
 \midrule
 \(0.9\) & \(0.63245553-0.02378090\,\ii\) & \(0.63245158-0.02378402\,\ii\) & \(0.63245158-0.02378402\,\ii\) & \(9.34\times 10^{-16}\) \\
 \(0.95\) & \(0.44721360-0.01735145\,\ii\) & \(0.44716720-0.01735253\,\ii\) & \(0.44716720-0.01735253\,\ii\) & \(1.22\times 10^{-16}\) \\
 \(0.99\) & \(0.20000000-0.00795161\,\ii\) & \(0.19996384-0.00795171\,\ii\) & \(0.19996384-0.00795171\,\ii\) & \(4.55\times 10^{-18}\) \\
 \(0.999\) & \(0.06324555-0.00252818\,\ii\) & \(0.06323303-0.00252818\,\ii\) & \(0.06323303-0.00252818\,\ii\) & \(3.06\times 10^{-19}\) \\
 \bottomrule
 \end{tabular}
 \caption{First overtone \(n=1\) at \(r_s=1\) for the same
 near-extremal RBS sequence as table~\ref{tab:rbs-ne0}.}
 \label{tab:rbs-ne1}
\end{table}
\FloatBarrier

The two radial methods agree at the eight decimal places displayed.
For every row, \(\Delta W\) is smaller than the change in the Leaver
root on raising the radial depth from \(1100\) to \(1750\) and the
working precision from \(61\) to \(80\) digits. The inversion index
changes from zero to \(n\) in this test. Thus \(\Delta W\) does not
measure the next instanton correction.

We repeat the fourth-order search at \(68\) and \(98\) digits.
For \(n=1,\ r_b=0.999\) an unrestricted step leaves the intended
branch. We retain the same initial guess and limit the relative
Newton step to \(2\times10^{-5}\). We identify the branch by the
condition \(\lvert\tfrac12-m_{2,\rm out}+\asw+n\rvert<\tfrac12\),
independently of the Leaver root. Halving the step bound twice leaves the displayed
frequency unchanged. All eight modes decay and approach the
superradiant threshold from above.

\subsection{Prompt modes in the JWKB approximation}
\label{sec:rbs-prompt}

The JWKB approximation for prompt modes probes the exterior barrier
with the horizon and infinity conditions of eq.~\eqref{eq:RBS-boundaries}.
Following ref.~\cite{Cipriani:2024ygw}, the real frequency is
estimated from the double turning point
\(Q_{\mathrm{JWKB}}(r_c,\omega_R)
=\partial_r Q_{\mathrm{JWKB}}(r_c,\omega_R)=0\).
A quadratic expansion about \(r_c\) relates the leading damping
rate to the local curvature,
\begin{equation}
 \begin{aligned}
 \frac{Q_{\mathrm{JWKB}}(r_c,\omega)}
                 {\sqrt{2\,\partial_r^2 Q_{\mathrm{JWKB}}(r_c,\omega)}}
       &\simeq-\ii\left(n+\tfrac12\right),\\
 \omega_I&\simeq-\left(n+\tfrac12\right)
  \frac{\sqrt{2\,\partial_r^2 Q_{\mathrm{JWKB}}}}
       {\partial_\omega Q_{\mathrm{JWKB}}+
        \partial_A Q_{\mathrm{JWKB}}\,\dd A/\dd\omega}
   \bigg|_{r_c,\omega_R}.
 \end{aligned}
 \label{eq:RBS-WKB}
\end{equation}
The outgoing branch gives a negative imaginary part.
In the JWKB calculation we expand \(A=A_{\ell m}(a\omega)\) through
\((a\omega)^4\). We make a separate approximation in the radial
potential \(Q\) of eq.~\eqref{eq:normal}. Writing
\(-A\Delta=-A(r-r_s)(r-r_b)-a^2A\), we retain the expanded eigenvalue
in the first term and replace \(A\) by \(\ell(\ell+1)\) in the second.
This gives
\begin{equation}
 Q_{\mathrm{JWKB}}
   =Q+\frac{a^2[A-\ell(\ell+1)]}{\Delta^2}.
 \label{eq:RBS-archived-Q}
\end{equation}
Since \(A-\ell(\ell+1)=O((a\omega)^2)\), this radial approximation
first affects the potential at order \(a^4\) for fixed \(\omega\)
and \(r\) away from the horizons.

\begin{table}[!htbp]
 \centering\small
 \begin{tabular}{cccc}
 \toprule
 \(\ell\) & JWKB & Leaver & Relative error in \(\omega_R\)\\
 \midrule
 $1$ & $0.54337-0.13286\,\ii$ & $0.58570-0.13027\,\ii$ & 7.227\% \\
 $2$ & $0.94455-0.13086\,\ii$ & $0.96950-0.12998\,\ii$ & 2.573\% \\
 $4$ & $1.72672-0.13013\,\ii$ & $1.74049-0.12987\,\ii$ & 0.791\% \\
 $6$ & $2.50298-0.12997\,\ii$ & $2.51250-0.12984\,\ii$ & 0.379\% \\
 $10$ & $4.05135-0.12987\,\ii$ & $4.05724-0.12983\,\ii$ & 0.145\% \\
 $15$ & $5.98457-0.12984\,\ii$ & $5.98856-0.12982\,\ii$ & 0.066\% \\
 $20$ & $7.91700-0.12983\,\ii$ & $7.92001-0.12982\,\ii$ & 0.038\% \\
 \bottomrule
 \end{tabular}
 \caption{Axisymmetric \(n=0\) prompt modes of the RBS at
 \(r_s=1\), \(r_b=4/5\), \(a=1/20\) and \(p=\xi^t\omega=0\).
 We show selected values of \(\ell\) between 1 and 20.}
 \label{tab:rbs}
\end{table}

\begin{figure}[!htbp]
 \centering
 \includegraphics[width=\linewidth]{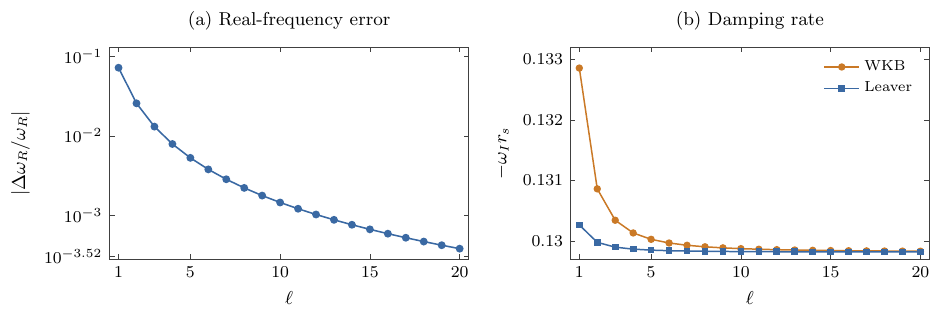}
 \caption{Fundamental axisymmetric modes of the RBS for the parameters of
 table~\ref{tab:rbs}. Left fractional error of the JWKB real frequency.
 Right decay rates \(-\ImPart\omega\) from JWKB and Leaver.}
 \label{fig:rbs}
\end{figure}

Figure~\ref{fig:rbs} shows the comparison for all multipoles
from \(\ell=1\) to \(20\).
At \(\ell=2\), the JWKB real
part is about \(2.6\%\) below the exact separated result. By
\(\ell=20\) the difference is about \(0.038\%\), and the absolute
difference of the decay rates is about \(1.3\times10^{-5}\).
This is the expected improvement of the barrier expansion at
fixed overtone and increasing angular momentum.

\FloatBarrier

\subsection{Eikonal modes and the Lyapunov exponent}
\label{sec:rbs-eikonal}

Consider the co-rotating branch \(m=\ell\gg1\) at fixed overtone \(n\).
The angular wave function localizes near the equator, where the associated
null ray has \(p=0\), \(P_\chi=0\) and separation constant \(K^2=J^2\).
We use \(E=-P_t\), \(J=P_\phi>0\) and \(K^2\) for the
geodesic constants. Their wave counterparts in the eikonal limit
are \(\omega\), \(m\) and \(A\), respectively. The angular momentum
\(J\) of the ray is distinct from the spin \(\mathcal J\) of the RBS. With \(\xi^t=0\), \(\omega=E\)
and \(m=J\) in eq.~\eqref{eq:C}, the radial Hamilton--Jacobi
equation reads~\cite{Bianchi:2025uis}
\begin{align}
 Q_{\rm geo}=P_r^2&=\frac{\mathcal R}{\Delta^2},\qquad
 \mathcal R=\mathcal C-J^2\Delta,\notag\\
 \mathcal R&=(r-r_b)\big[r^3 E^2-(r-r_s)J^2-2a_s r_s E J\big]
 +\big[a^2 r(r+r_s)-a_s^2r_b r_s\big]E^2 .
 \label{eq:rbs-ray}
\end{align}
The critical radius \(r_c>r_+\) and energy \(E_c\) satisfy
\(\mathcal R=\partial_r\mathcal R=0\). The null condition gives
\(\Omega_c=(\dd\phi/\dd t)_c=E_c/J\) since the momentum along \(y\)
vanishes. We follow the root that tends to \(r_0=3r_s/2\) as \(a\to0\).

We expand at fixed \(r_s>r_b>0\), with \(2a/(r_s-r_b)\ll1\).
This limit is distinct from the near-extremal regime of
section~\ref{sec:rbs-ne}. Define
\begin{equation}
 \Omega_0=\frac{2}{3\sqrt{3}\,r_s},\qquad
 x=\frac{r_b}{3r_s-2r_b},\qquad
 \zeta=a_s\Omega_0=\frac{2a}{3\sqrt{3r_s(r_s-r_b)}} .
 \label{eq:rbs-slow}
\end{equation}
\needspace{10\baselineskip}
We solve the two conditions order by order for \(r_c\) and the
impact parameter \(J/E_c\). Inverting the latter series at fixed
\(J\), we obtain
\begin{align}
 \frac{r_c}{r_0}
 &=1-2\zeta-(2+3x+3x^2)\zeta^2
 -(5+15x+24x^2+24x^3)\zeta^3 \notag\\
 &\quad-2(8+36x+81x^2+126x^3+99x^4+18x^5)\zeta^4
 +O(\zeta^5),\label{eq:rbs-rc}\\
 \frac{E_c}{J\Omega_0}
 &=1+2\zeta+\frac{11+9x}{2}\zeta^2+18(1+x)^2\zeta^3 \notag\\
 &\quad+\frac{523+1746x+1935x^2+792x^3+108x^4}{8}\zeta^4
 +O(\zeta^5).
 \label{eq:rbs-ec}
\end{align}
The growth of a radial displacement in asymptotic time,
\(\delta r(t)\propto e^{\lambda_t t}\), defines the Lyapunov
exponent~\cite{Cardoso2009}. On the equator the Hamiltonian is
\(2H=\Delta(P_r^2-Q_{\rm geo})/r^2\), so Hamilton's equations give
\(\dd r/\dd t=2P_r/(\partial_E Q_{\rm geo})\) at fixed \(J,p\).
Expanding about the double root on the unstable branch yields
\begin{equation}
 \lambda_t=
 \left.\frac{\sqrt{2\,\partial_r^2 Q_{\rm geo}}}
 {\partial_E Q_{\rm geo}}\right|_{r_c,E_c}
 =\left.\frac{\Delta\sqrt{2\,\partial_r^2\mathcal R}}
 {\partial_E\mathcal R}\right|_{r_c,E_c}.
 \label{eq:rbs-lambda}
\end{equation}
The static value is
\(\lambda_0=\Omega_0/\sqrt{1+2x}=2\sqrt{3r_s-2r_b}/(9r_s^{3/2})\).
Through second order in the spin we find
\begin{equation}
 \frac{\lambda_t}{\lambda_0}
 =1-2x\zeta-(2+9x+8x^2+9x^3)\zeta^2+O(\zeta^3).
 \label{eq:rbs-lambda-series}
\end{equation}
The convention \(\dd r/\dd t\simeq-2\lambda(r-r_c)\) on approach to
the orbit~\cite{Bianchi2023TopStars} gives \(\lambda_t=2\lambda\).

At leading order in \(\ell\), \(A_{\ell\ell}=\ell^2+O(\ell)\).
Setting \(J=\ell\) in eq.~\eqref{eq:rbs-ray} therefore gives the
leading potential in eq.~\eqref{eq:normal}. The curvature term in
eq.~\eqref{eq:RBS-WKB} then reduces to eq.~\eqref{eq:rbs-lambda}.
Keeping the leading real and imaginary parts separately gives
\begin{equation}
 \omega_{\ell\ell n}^{\rm eik}
 =\ell\,\Omega_c-\ii\left(n+\tfrac12\right)\lambda_t .
 \label{eq:rbs-eikonal}
\end{equation}
For the complex frequency we retain both series through \(\zeta^2\).
To first order in spin, the orbital frequency increases by a fraction
\(2\zeta\) and the damping rate decreases by a fraction \(2x\zeta\).
The linear change in damping vanishes in the Kerr limit \(r_b\to0\).
The axisymmetric frequencies in table~\ref{tab:rbs} probe a different
angular sector.

\Needspace{10\baselineskip}
\subsection{Amplification factor}\label{sec:rbs-amp}

We now send a monochromatic wave of frequency \(\omega>0\) towards
the RBS. We retain the ingoing condition at the
horizon and allow an incident and a reflected wave at infinity.
We follow the matching procedure of ref.~\cite{Cipriani:2024ygw}.
For the neutral scalar with \(p=0\) the frequency shift at the
horizon comes entirely from rotation.

We use the dictionary~\eqref{eq:rbs-dictionary} with
\(\Lambda=2\ii d\omega\), \(s=\sqrt{\bar u}\) and
\(\beta_+=(\omega-m\Omega_H)/(2\kappa_H)\).
We normalize the ingoing solution by \(R\sim z^{-\ii\beta_+}\)
at the horizon. The signed difference \(m_1-m_2=2\ii\beta_+\)
keeps this boundary condition fixed as \(\omega\) crosses the
superradiant threshold. In the far region we complete the outgoing
solution of eq.~\eqref{eq:rbs-near-far} with its incoming counterpart,
\begin{equation}
 \Psi_{\rm F}=(\Lambda z)^{1/2+s}
 \sum_{\sigma=\pm1} A_\sigma e^{\sigma\Lambda z/2}
 U\bigl(\tfrac12+s-\sigma m_3,1+2s,-\sigma\Lambda z\bigr).
 \label{eq:amp-far}
\end{equation}
The large-\(z\) asymptotics of the Tricomi function give
\begin{align}
 \Psi_{\rm F}&\sim Y_+ e^{\Lambda z/2}z^{m_3}
                 +Y_- e^{-\Lambda z/2}z^{-m_3},\notag\\
 Y_+&=A_+\Lambda^{1/2+s}(-\Lambda)^{m_3-1/2-s},
 \qquad Y_-=A_-\Lambda^{-m_3}.
 \label{eq:amp-Y}
\end{align}
Here \(Y_+\) and \(Y_-\) are the reflected and incident amplitudes.
Since \(m_3\) is imaginary, the choice of argument affects the
modulus of the amplitudes. We take \(\arg\Lambda=\pi/2\) and
\(\arg(-\Lambda)=-\pi/2\).

In the overlap \(1\ll z\ll|\Lambda|^{-1}\) we equate the coefficients
of \(z^{1/2+js}\), \(j=\pm1\), in the horizon solution
\(\Psi_{\rm N}\) and in eq.~\eqref{eq:amp-far}. For \(2s\notin\mathbb Z\)
the two matching equations are
\begin{align}
 N_j&=F_{j,+}Y_+ + F_{j,-}Y_- ,\notag\\
 N_j&=\frac{\Gamma(1-m_1+m_2)\Gamma(2js)}
 {\Gamma(\tfrac12-m_1+js)\Gamma(\tfrac12+m_2+js)},\qquad
 F_{j,\sigma}=\frac{\Gamma(-2js)(-\sigma\Lambda)^{1/2+js-\sigma m_3}}
 {\Gamma(\tfrac12-js-\sigma m_3)} .
 \label{eq:amp-connection}
\end{align}
This leading matching approximation retains the Coulomb phase
and omits instanton corrections (\(n_{\rm inst}=0\)).

With the normalization of eq.~\eqref{eq:heun-z}, the conserved
current is \(\mathcal J_r=d\,\ImPart(\Psi^*\partial_z\Psi)\).
Its values at the horizon and at infinity are \(-d\beta_+\) and
\(d^2\omega(|Y_+|^2-|Y_-|^2)\), respectively. The fractional gain
in reflected energy is therefore
\begin{equation}
 Z=\left|\frac{Y_+}{Y_-}\right|^2-1
   =-\frac{\beta_+}{d\omega\,|Y_-|^2}
   =-\frac{\omega-m\Omega_H}{\omega}\,|\mathcal T_{\rm sc}|^2 .
 \label{eq:rbs-gain}
\end{equation}
The last equality uses eq.~\eqref{eq:rbs-flux}. For
\(0<\omega<m\Omega_H\) the energy flux into the horizon is negative
and \(Z>0\). Above the threshold the RBS absorbs energy.
For the RTS in the \(\hat p=0\) sector, the regular cap
carries no flux, hence \(Z_{\rm RTS}=0\).

\begin{figure}[!htbp]
 \centering
 \includegraphics[width=\linewidth]{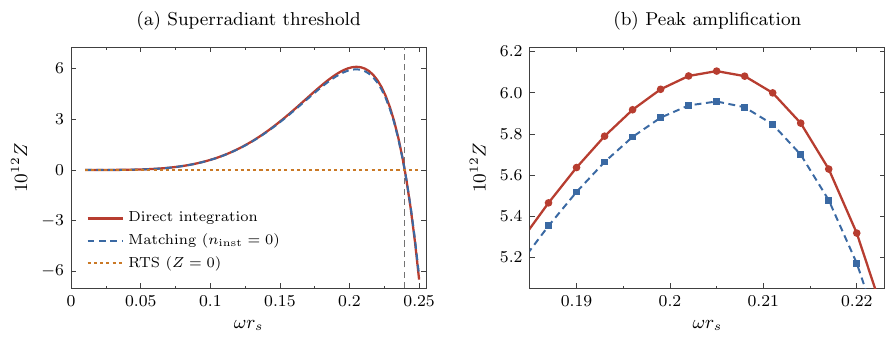}
 \caption{Amplification of the \(\ell=m=2\) scalar wave at \(p=0\)
 for an RBS with \(r_s=1\), \(r_b=4/5\) and \(a=1/20\).
 Both radial calculations use \(A=6\). The vertical line marks
 \(m\Omega_H\). The horizontal line gives the zero gain of a regular
 cap. The right panel resolves the peak.}
 \label{fig:rbs-amplification}
\end{figure}

\Needspace{6\baselineskip}
Figure~\ref{fig:rbs-amplification} tests eq.~\eqref{eq:amp-connection}
against direct integration of eq.~\eqref{eq:radial} at fixed \(A=6\).
We integrate the ingoing Frobenius solution outwards and project
\(R,R'\) onto the asymptotic waves. The horizon current in
eq.~\eqref{eq:rbs-gain} avoids subtracting nearly equal fluxes.
Varying both endpoints and raising the far-field order from 14 to 18
changes nonzero gains by less than \(10^{-10}\) in relative terms.

Both curves vanish at \(m\Omega_H r_s\simeq0.239661\).
Weak transmission through the centrifugal barrier limits the gain.
The largest sampled gain occurs at \(\omega r_s=0.205\), where direct
integration gives \(Z=6.1052\times10^{-12}\) and matching gives \(5.9575\times10^{-12}\),
a difference of \(2.42\%\). The largest relative error on the grid
\(\omega r_s=0.010,0.013,\ldots,0.250\) is \(3.48\%\) at the upper end.
The decaying modes in tables~\ref{tab:rbs-ne0} and~\ref{tab:rbs-ne1}
have real frequencies above their respective thresholds.
\FloatBarrier

\section{Conclusions}

In this work, we have investigated massless scalar perturbations of
rotating topological stars and rotating black strings in the sector
of vanishing asymptotic KK momentum. The different analytical and
numerical approaches adopted throughout this work yield mutually
consistent results and agree with those of
ref.~\cite{Bianchi:2026lwm} whenever a direct comparison is possible.

As far as the QNM spectrum is concerned, particular emphasis has
been placed on deriving analytical estimates for the rotating black
string in the near-extremal regime, where the co-rotating modes
approach the superradiant threshold. From the gauge-theory
perspective, this regime admits a particularly simple description
in terms of the weak-coupling limit of the associated quantum
Seiberg--Witten theory. The analytical predictions are in good
agreement with the numerical results obtained using Leaver's method.

Concerning tidal deformations, complementing the analysis of
ref.~\cite{Bianchi:2026lwm}, we have focused on the resonant
structure of the dynamical tidal Love numbers and its intimate
connection with the metastable QNMs supported by smooth,
horizonless geometries. These long-lived modes arise from the
trapping of radiation between the regular cap and the exterior
potential barrier and can manifest themselves as echoes in the
late-time ringdown signal. Such signatures could provide a
promising observational means of distinguishing the black holes
of general relativity from regular compact objects, such as
fuzzballs~\cite{Lunin:2001jy} and topological stars.
The interest in these geometries extends beyond their
phenomenological implications, as they offer a possible resolution
of the black hole information paradox by replacing the event
horizon with a smooth geometry compatible with unitary evolution.

Finally, on the black-string branch, we have investigated
rotational superradiance and computed the amplification factor
both analytically and numerically, finding good agreement between
the two approaches. On the solitonic branch, the amplification
factor vanishes identically as a direct consequence of the absence
of absorption at the regular cap.

A natural extension of the present work would be to investigate
binary systems involving an RTS within the self-force framework.
A first step in this direction has already been taken in
ref.~\cite{Bianchi:2026lwm}, where the MST construction of the
solutions to the homogeneous wave equation has been partially
developed. To make analytical calculations tractable, these
solutions would need to be systematically expanded in the
post-Newtonian (PN) regime.

A preliminary, yet nontrivial, calculation would consist in
computing the scalar radiation emitted by a particle moving along
a circular orbit around an RTS, with the aim of identifying
deviations from the corresponding energy flux in the Kerr
background. As suggested by previous investigations of
nonrotating TSs~\cite{Bianchi:2024rod,DiRusso:2025lip}, such
deviations are typically absent at leading PN order. At subleading
order, the dependence on the additional parameters associated
with the fluxes supporting the geometry and the presence of the
extra compact dimension becomes manifest, although the GR result
can still be recovered by formally setting these parameters to
zero. At subsubleading order, however, genuine discrepancies
arise as a consequence of the different boundary conditions
imposed at the regular cap of the soliton and at the event
horizon of the black hole.

Finally, on a more speculative note, an intriguing open question
is whether gravitational perturbations of RTSs admit a separation
of variables, at least in some sectors of the theory. In the
nonrotating case, the odd-parity sector was shown to be amenable
to an analytical treatment in \cite{Bena:2024hoh}. The recent
breakthrough by Hintz \cite{Hintz:2026jiw} in establishing the separability of the
coupled gravitational and electromagnetic perturbations of
Kerr--Newman black holes may offer a fresh perspective on this
long-standing problem. It would be particularly interesting to
explore whether the mathematical structures underlying this
result can be extended to higher-dimensional, smooth and
horizonless geometries, paving the way for an analytical
investigation of their gravitational stability and ringdown
spectrum.

\appendix

\section{Numerical spectra}\label{app:modes}
\renewcommand{\thetable}{\thesection.\arabic{table}}
\renewcommand{\theHtable}{appendix.\thesection.\arabic{table}}
\setcounter{table}{0}

Tables~\ref{tab:app-r08} and \ref{tab:app-r09} give selected Leaver
sequences in the sector \(p=\xi^t\omega\). The geometry has
\(r_b=1\), \(h=1\), \(q=2\). We use \(m=0\) for \(\ell=0\) and \(m=2\)
for the other multipoles. In table~\ref{tab:app-r08} and
figure~\ref{fig:spectrum} we use a radial depth of 400 for the
\(\ell=2,6,10\) fundamentals and the first four \(\ell=2\) overtones.
For the monopole fundamental we use a radial depth of 700.
For the \(\ell=30\) fundamental we use the exact ratio
\(4/5\) and 50-digit arithmetic. At depths 100 and 200 the values of
\(-\ImPart(\omega r_b)\) are \(8.4259740\times10^{-9}\) and
\(8.4259736\times10^{-9}\). The remaining entries at this separation
retain the original truncation. At \(r_s/r_b=9/10\) the broader
modes were followed by continuation in \(r_s/r_b\).

For the \(\ell=30,m=2\) sequence at \(r_s/r_b=9/10\) in
table~\ref{tab:app-l30}, the first four roots were computed
at 66-digit working precision and compared between radial depths
540 and 790. The next six were compared between depths 620 and 850.
Increasing the working precision to 86 digits and the radial depth
to 1050 reproduces the fundamental width to the digits shown.

\begin{table}[!htbp]
 \centering\small\setlength{\tabcolsep}{4.5pt}
 \begin{tabular}{ccccc}
 \toprule
 \(n\) & \(\ell=0\) & \(\ell=2\) & \(\ell=6\) & \(\ell=10\)\\
 \midrule
 $0$ & \(0.366357-0.104028\,\ii\) & \(1.448381-0.153301\,\ii\) & \(3.330868-0.048392\,\ii\) & \(5.210140-0.012725\,\ii\) \\
 $1$ & $0.67003-0.43240\,\ii$ & \(1.646809-0.433587\,\ii\) & $3.48797-0.21606\,\ii$ & $5.35578-0.11822\,\ii$ \\
 $2$ & $1.02742-0.77684\,\ii$ & \(1.888150-0.758954\,\ii\) & $3.66978-0.43586\,\ii$ & $5.52106-0.28549\,\ii$ \\
 $3$ & $1.39843-1.11884\,\ii$ & \(2.164791-1.106086\,\ii\) & $3.86901-0.69022\,\ii$ & $5.69955-0.48645\,\ii$ \\
 $4$ & $1.77461-1.45834\,\ii$ & \(2.468258-1.461455\,\ii\) & $4.08417-0.97062\,\ii$ & $5.88911-0.71332\,\ii$ \\
 $5$ & $2.15285-1.79713\,\ii$ & $2.79084-1.81852\,\ii$ & $4.31453-1.27119\,\ii$ & $6.08882-0.96128\,\ii$ \\
 \bottomrule
 \end{tabular}
 \caption{Selected Leaver modes of the RTS at \(r_s/r_b=4/5\).}
 \label{tab:app-r08}
\end{table}

\begin{table}[!htbp]
 \centering\small\setlength{\tabcolsep}{4.5pt}
 \begin{tabular}{ccccc}
 \toprule
 \(n\) & \(\ell=0\) & \(\ell=2\) & \(\ell=6\) & \(\ell=10\)\\
 \midrule
 $0$ & $0.28555-0.03647\,\ii$ & $1.16860-0.01758\,\ii$ & $2.55289-8.93\times10^{-7}\,\ii$ & $3.89568-2.99\times10^{-12}\,\ii$ \\
 $1$ & $0.53005-0.19574\,\ii$ & $1.33622-0.12753\,\ii$ & $2.76806-0.00095\,\ii$ & $4.13728-1.76\times10^{-8}\,\ii$ \\
 $2$ & $0.81421-0.37298\,\ii$ & $1.53848-0.28460\,\ii$ & $2.93031-0.03436\,\ii$ & $4.35782-2.16\times10^{-5}\,\ii$ \\
 $3$ & $1.10920-0.54818\,\ii$ & $1.76539-0.45891\,\ii$ & $3.09215-0.13122\,\ii$ & $4.54325-0.00435\,\ii$ \\
 $4$ & $1.40830-0.72179\,\ii$ & $2.01073-0.64071\,\ii$ & $3.27278-0.25418\,\ii$ & $4.69140-0.05319\,\ii$ \\
 $5$ & $1.70937-0.89441\,\ii$ & $2.26958-0.82509\,\ii$ & $3.46595-0.39339\,\ii$ & $4.85234-0.14610\,\ii$ \\
 \bottomrule
 \end{tabular}
 \caption{Selected Leaver modes of the RTS at \(r_s/r_b=9/10\).}
 \label{tab:app-r09}
\end{table}

\begin{table}[!htbp]
 \centering\small
 \begin{tabular}{ccc}
 \toprule
 \(n\) & \(r_s/r_b=4/5\) & \(r_s/r_b=9/10\)\\
 \midrule
 $0$ & \(14.505859-8.426\times 10^{-9}\,\ii\) & $10.5711930-2.87\times10^{-41}\,\ii$ \\
 $1$ & $14.7263167-4.04\times10^{-5}\,\ii$ & $10.8328571-2.24\times10^{-36}\,\ii$ \\
 $2$ & $14.8981080-0.009676\,\ii$ & $11.0893700-5.29\times10^{-32}\,\ii$ \\
 $3$ & $15.0347237-0.080346\,\ii$ & $11.3404456-5.64\times10^{-28}\,\ii$ \\
 $4$ & $15.1856565-0.192458\,\ii$ & $11.5857329-3.22\times10^{-24}\,\ii$ \\
 $5$ & $15.3450655-0.325855\,\ii$ & $11.8247939-1.09\times10^{-20}\,\ii$ \\
 $6$ & $15.5104446-0.476355\,\ii$ & $12.0570680-2.28\times10^{-17}\,\ii$ \\
 $7$ & $15.6808092-0.641397\,\ii$ & $12.2818124-3.07\times10^{-14}\,\ii$ \\
 $8$ & $15.8556176-0.819211\,\ii$ & $12.4979928-2.67\times10^{-11}\,\ii$ \\
 $9$ & $16.0345280-1.008464\,\ii$ & $12.7040541-1.47\times10^{-8}\,\ii$ \\
 \bottomrule
 \end{tabular}
 \caption{Selected high-multipole Leaver frequencies at
 \(\ell=30\), \(m=2\). The two columns use the same spin integers and
 condition \(\hat p=0\) at both cap separations.}
 \label{tab:app-l30}
\end{table}

Table~\ref{tab:app-di} compares the two numerical methods at
\(r_s/r_b=4/5\). Its differences use the two unrounded frequencies
from the same run. In particular the Leaver width
\(8.41\times10^{-9}\) in the first row predates the precision check
above. The discrepancy increases for heavily damped poles, for which
outgoing data at a finite radius are sensitive to the endpoint.
The last two rows compare positions in two lists without assigning
a common overtone.

\begin{table}[!htbp]
 \centering\small
 \begin{tabular}{cccc}
 \toprule
 Index & Leaver & Direct integration & \(\lvert\Delta\omega\rvert\)\\
 \midrule
 $0$ & $14.505858547-8.41\times10^{-9}\,\ii$ & $14.505858547-8.43\times10^{-9}\,\ii$ & $2.06\times10^{-11}$ \\
 $1$ & $14.726316683-4.04\times10^{-5}\,\ii$ & $14.726316683-4.04\times10^{-5}\,\ii$ & $9.21\times10^{-12}$ \\
 $2$ & $14.898107970-0.0096761\,\ii$ & $14.898107970-0.0096761\,\ii$ & $1.42\times10^{-11}$ \\
 $3$ & $15.034723715-0.0803462\,\ii$ & $15.034723715-0.0803462\,\ii$ & $3.01\times10^{-11}$ \\
 $4$ & $15.185656460-0.1924582\,\ii$ & $15.185656366-0.1924583\,\ii$ & $1.43\times10^{-7}$ \\
 $5$ & $15.345065521-0.3258546\,\ii$ & $15.333919711-0.3114032\,\ii$ & $0.0183$ \\
 $6$ & $15.510444603-0.4763548\,\ii$ & $15.503551014-0.3301257\,\ii$ & $0.1464$ \\
 \bottomrule
 \end{tabular}
 \caption{Original Leaver and direct-integration spectra at
 \(\baseRTS\), \(\ell=30\), \(m=2\) and \(\hat p=0\).
 The index records the order within the displayed sequences.}
 \label{tab:app-di}
\end{table}
\FloatBarrier

\section{Angular eigenvalue conventions}\label{app:angular}
The angular expansions use \(c=ak\) and depend on the azimuthal number only through \(|m|\).
For the angular CF, set
\(S=e^{c\chi}(1-\chi^2)^{|m|/2}\sum_{n\geq0}v_n(1+\chi)^n\).
The angular recurrence has coefficients
\begin{align}
 a_n^\theta&=-2(n+1)(n+|m|+1),\notag\\
 b_n^\theta&=n(n-1)+2n(|m|+1-2c)-2c(|m|+1)
                   +|m|(|m|+1)-c^2-A,\notag\\
 c_n^\theta&=2c(n+|m|).
 \label{eq:angular-rec}
\end{align}
We select the eigenvalue continuous from \(\ell(\ell+1)\)
at \(c=0\).

\needspace{14\baselineskip}
For the RTS tidal response and the finite-radius integrations of
section~\ref{sec:qnm}, the
expansion through \(c^6\) can be written using the matrix elements
of \(-\chi^2\) in the spherical basis. Define
\begin{align}
 b_L&=\sqrt{\frac{L^2-m^2}{4L^2-1}},\qquad b_{|m|}=0,\qquad
 V_L=-b_L^2-b_{L+1}^2,\notag\\
 V_{\ell,\ell+2}&=-b_{\ell+1}b_{\ell+2},\qquad
 V_{\ell,\ell-2}=-b_{\ell}b_{\ell-1},\qquad
 D_L=\ell(\ell+1)-L(L+1).
 \label{eq:angular-couplings}
\end{align}
Then
\begin{equation}
 A_{\ell m}=
 \ell(\ell+1)+c^2 V_\ell+
 c^4\sum_{L=\ell\pm2}\frac{V_{\ell L}^2}{D_L}
 +c^6\sum_{L=\ell\pm2}
          \frac{V_{\ell L}^2(V_L-V_\ell)}{D_L^2}+O(c^8),
 \label{eq:angular-c6}
\end{equation}
where terms with \(L<|m|\) are absent.

For the RBS, both solvers in tables~\ref{tab:rbs-ne0} and~\ref{tab:rbs-ne1}
evaluate \(A_{\ell m}(a\omega)\) at their own frequencies. The JWKB
calculation uses the angular series through \(c^4\) with the radial
truncation in eq.~\eqref{eq:RBS-archived-Q}. Both scattering calculations in
section~\ref{sec:rbs-amp} use \(A=6\).
\FloatBarrier

\bibliographystyle{JHEP}
\bibliography{references}
\end{document}